%% file: sphere-sections.tex
\documentclass[11pt]{article}
\usepackage[margin=1in]{geometry}
\usepackage[T1]{fontenc}
\usepackage{lmodern,microtype}
\usepackage{amsmath,amssymb,amsthm,mathtools}
\usepackage{aliascnt}
\usepackage{tikz}
\usetikzlibrary{arrows.meta,calc,angles,quotes}
\usepackage[colorlinks=true,linkcolor=blue!55!black,citecolor=blue!55!black,urlcolor=blue!55!black]{hyperref}
\usepackage[nameinlink,noabbrev]{cleveref}
\hypersetup{pdftitle={Improved Sampling Bounds for Restricted Delaunay Triangulations via Sphere Sections},
 pdfauthor={Marc Khoury},
 pdfsubject={Research manuscript on restricted Delaunay sampling bounds},
 pdfkeywords={restricted Delaunay triangulation, local feature size, surface reconstruction, triangle orientations, sphere sections}}
\newtheorem{theorem}{Theorem}[section]
\newaliascnt{lemma}{theorem}
\newtheorem{lemma}[lemma]{Lemma}
\aliascntresetthe{lemma}
\newaliascnt{proposition}{theorem}
\newtheorem{proposition}[proposition]{Proposition}
\aliascntresetthe{proposition}
\newaliascnt{corollary}{theorem}
\newtheorem{corollary}[corollary]{Corollary}
\aliascntresetthe{corollary}
\theoremstyle{remark}
\newaliascnt{remark}{theorem}

\aliascntresetthe{remark}
\crefname{theorem}{Theorem}{Theorems}
\crefname{lemma}{Lemma}{Lemmas}
\crefname{proposition}{Proposition}{Propositions}
\crefname{corollary}{Corollary}{Corollaries}
\crefname{remark}{Remark}{Remarks}
\crefname{section}{Section}{Sections}
\crefname{figure}{Figure}{Figures}
\newcommand{\R}{\mathbb R}

\newcommand{\lfs}{\operatorname{lfs}}
\newcommand{\dist}{\operatorname{dist}}
\newcommand{\Vor}{\operatorname{Vor}}
\newcommand{\Del}{\operatorname{Del}}

\newcommand{\relint}{\operatorname{relint}}
\newcommand{\bd}{\operatorname{bd}}
\newcommand{\eps}{\varepsilon}
\newcommand{\norm}[1]{\lVert #1\rVert}
\newcommand{\RD}{\Del|_{\Sigma}V}
\newcommand{\cn}{c_0}

\title{Improved Sampling Bounds for Restricted Delaunay\\
Triangulations via Sphere Sections}
\author{Marc Khoury\\[2pt]
\small\href{mailto:khoury@eecs.berkeley.edu}{\texttt{khoury@eecs.berkeley.edu}}}
\date{}
\begin{document}
\maketitle
\begin{abstract}
Let $V$ be a finite $\eps$-sample of a smooth, closed surface
$\Sigma\subset\R^3$, with sampling density measured by local feature size.
We prove that the restricted Delaunay subdivision is homeomorphic to
$\Sigma$ if $\eps\leq0.634$ and no ambient Voronoi vertex lies on
$\Sigma$. This improves the $0.3245$ bound of Shewchuk while retaining
the same hypotheses. The key step concerns the curve cut out by a small
sphere centered on the surface. We prove that every triangle inscribed
in this curve has an orientation consistent with the surface normals
at its vertices and at the sphere center. The proof follows the rotation
of projected chords and bounds its sign using opposite-side empty
tangent balls. These orientations establish uniqueness of restricted
Voronoi vertices and connectivity of restricted Voronoi edges. A separate
radial-flow argument proves that restricted Voronoi cells are disks with
star-shaped tangent-plane projections for $\eps\leq2/3$. Together, these
intersection properties yield the homeomorphism.
The arguments apply at $C^{1,1}$ regularity and allow polygonal Delaunay
faces. Explicit algebraic inequalities establish the sampling constants.
\end{abstract}

\section{Introduction}
Surface reconstruction and mesh generation seek to approximate a smooth
surface by a finite triangle mesh. Alongside geometric accuracy, a basic
requirement is that the mesh be homeomorphic to the surface it represents.
For a construction based on sampled surface points, this raises the
question of how densely the surface must be sampled to guarantee that
homeomorphism. Such sampling guarantees underlie Voronoi-based reconstruction
methods, including the Crust and Cocone algorithms
\cite{amenta-bern1999,amenta-choi-dey-leekha2002}, and Delaunay surface
meshing \cite{boissonnat-oudot2005,cheng-dey-shewchuk2013}.

The restricted Delaunay triangulation is a central construction in this
theory. Given a smooth, closed surface $\Sigma\subset\R^3$ and a finite
set of sites $V\subset\Sigma$, it retains each face of the
three-dimensional Delaunay subdivision whose dual Voronoi face
intersects $\Sigma$. The surface therefore determines which faces are
used to form the mesh. The central question is how densely $V$ must
sample $\Sigma$ to guarantee that this complex is homeomorphic to
$\Sigma$. Edelsbrunner and Shah's Topological Ball Theorem
\cite{edelsbrunner-shah1997} relates this question to the topology of
the intersections between $\Sigma$ and the Voronoi diagram of $V$. The
restricted complex also plays a role in reconstruction from points
alone: Khoury and Shewchuk~\cite{khoury-shewchuk2016} use fixed points
of the restricted Delaunay operator to obtain a provably correct
surface reconstruction algorithm.

The required sampling density should adapt to the surface: tightly
curved regions and closely spaced sheets require more sites than broad,
well-separated regions. The standard $\eps$-sampling model
\cite{amenta-bern1999} measures spacing relative to the local feature
size $\lfs(p)$, the distance from $p$ to the closed medial axis.
The medial axis consists of points with more than one nearest surface
point, together with their limit points. A set $V$ is an $\eps$-sample
if every $p\in\Sigma$ has a site within $\eps\lfs(p)$. Increasing
$\eps$ permits larger gaps between samples relative to this local
geometric scale.

For standard $\eps$-samples, Dey's analysis gives a restricted Delaunay
homeomorphism guarantee for $\eps\leq0.18$
\cite[Chapter 3]{dey2007}. Shewchuk~\cite[Theorem 18]{shewchuk2026}
recently improved this to $\eps\leq0.3245$. He also obtains a
$0.4132$ bound for \emph{Voronoi samples}, which measure feature size
at the sites; the standard sampling condition measures it at every
surface point. We raise the standard $\eps$-sample bound to $0.634$
under the same hypotheses as Shewchuk. This nearly doubles the
admissible sampling parameter, increasing it by $95.4\%$.

\begin{theorem}[Restricted Delaunay homeomorphism]\label{thm:main}
Let $\Sigma\subset\R^3$ be a smooth, closed surface, with
$\inf_{p\in\Sigma}\lfs(p)>0$, and let $V\subset\Sigma$ be a finite
$\eps$-sample with $\eps\leq317/500=0.634$.
Suppose no vertex of the three-dimensional Voronoi diagram $\Vor V$
lies on $\Sigma$. Then the underlying space of the restricted Delaunay
subdivision $\RD$ is homeomorphic to $\Sigma$. The same is true after
its polygonal faces are subdivided into triangles.
\end{theorem}

Here and throughout, ``closed'' means compact and without boundary.
We use the same surface assumptions as Shewchuk~\cite{shewchuk2026};
$C^{1,1}$ regularity suffices for the arguments below.

Attali et al.~\cite[Theorem 29]{attali-et-al2025} prove a related
restricted Delaunay homeomorphism guarantee for $C^2$ surfaces when
every surface point has a site within $0.225$ times the reach, assuming
transverse Voronoi intersections. The reach is
$\inf_{p\in\Sigma}\lfs(p)$, so this condition controls spacing everywhere
by the smallest feature size on the surface. Our bound of
$0.634\lfs(p)$ allows larger gaps and adapts to the local geometry.

Bjerkevik~\cite[Theorem 20]{bjerkevik2022} gives a complementary limit
on reconstruction from samples: two surfaces with different numbers
of connected components can share a $0.72$-sample. Thus the topology
cannot always be recovered from the points alone at $\eps=0.72$.
Our bound lies only $0.086$ below this threshold, compared with
$0.3955$ for Shewchuk's bound.
Here $0.72$ is a benchmark from reconstruction using $V$ alone;
\cref{thm:main} guarantees correctness of the restricted complex
determined by both $\Sigma$ and $V$.

\paragraph{The geometric idea.}
The proof separates the cell topology from the orientation estimates
needed for restricted vertices and edges.
Fix a surface point $u$ and intersect the surface with a sphere of radius
$s\leq\eps\lfs(u)$. We study the resulting intersection curve. The
property we need is that every triangle inscribed in this curve can be
oriented consistently with the surface normals at $u$ and at its three
vertices. At a restricted Voronoi vertex, the inscribed triangle is formed
by three nearest sites. Orient the dual Voronoi edge using the normal at
one of its sites. The triangle-orientation theorem then makes every surface
crossing along that direction an outward crossing.

Fix a point $p$ on the section and let $q$ travel around the curve in
its positive direction. Project the chord from $p$ to $q$ onto $T_p\Sigma$.
The empty-ball estimates and the sphere constraint place all projected
endpoints $q\ne p$ in the same open half-plane, bounded by the section's
tangent line at $p$. We show that the projected chord rotates strictly
counterclockwise in the plane oriented by $n_p$. If $q_1$ and $q_2$ are
encountered in that order after $p$, the angle swept from the projected
chord to $q_1$ to the projected chord to $q_2$ therefore lies strictly between
$0$ and $\pi$. The projected triangle has positive oriented area, so
$pq_1q_2$ is oriented consistently with the surface normal at $p$.

The central estimate compares opposite-side tangent balls at two section
points. Their disjointness bounds the derivative of the projected chord
angle. A second estimate relates the chord length to its direction and
the surface normal, retaining information that a diameter bound would
lose. Together they reduce the sign to a rational inequality in three
variables. An algebraic argument using monotonicity and completing
squares establishes this inequality for $\eps\leq0.634$. The argument applies uniformly to every inscribed
triangle, including arbitrarily thin ones.

Tangent-plane projections also appear in general triangulation
criteria: Boissonnat et al.~\cite{boissonnat-et-al2021} give local
conditions involving simplex size, quality, and disjoint projected
interiors. Here the orientation estimate uses only the feature-size
bound on the section radius.

The homeomorphism proof follows Shewchuk's order: restricted cells,
then restricted vertices, then restricted edges. We begin with cells
because their disk structure will help establish edge connectivity.
A flow that contracts each cell's tangent-plane projection radially
toward its site gives the following result.

\begin{theorem}[Restricted cells]\label{thm:cells-intro}
If $V$ is a finite $\eps$-sample with $\eps\leq2/3$, each restricted
Voronoi cell $C_{v_i}=\Sigma\cap\Vor v_i$ is a topological closed disk.
Orthogonal projection onto $T_{v_i}\Sigma$ is a homeomorphism on $C_{v_i}$,
and its image is star-shaped about $v_i$, with every open radial segment
contained in the image's interior. Its boundary is
$\Sigma\cap\bd(\Vor v_i)$. No Voronoi $2$-face intersects $\Sigma$
tangentially. This theorem does not require the exclusion of ambient
Voronoi vertices on $\Sigma$.
\end{theorem}

Shewchuk proves the corresponding cell and star-shaped properties for
$\eps<\xi/(1+\xi)\simeq0.440137$, where
$\xi=\sqrt{(\sqrt5-1)/2}$~\cite[Corollary 9]{shewchuk2026}.
Since $2/3$ exceeds $0.634$, the sampling bound in \cref{thm:main}
is determined by the orientation estimate used for restricted vertices
and edges.

\paragraph{How the proof fits together.}
We apply the topological criterion in \cref{sec:prelim} by showing
that the nonempty intersections of $\Sigma$ with Voronoi cells,
$2$-faces, and edges are disks, intervals, and points, with compatible
interiors and boundaries. The empty-ball estimates in \cref{sec:balls}
support both the radial contraction of cells in \cref{sec:cells} and
the direct triangle-orientation theorem in \cref{sec:orientation}.
In \cref{sec:global}, the orientation theorem gives each crossing of
an ambient Voronoi edge the same sign, proving uniqueness. Shewchuk's
two-chain argument then counts the endpoints of a restricted edge and
proves connectivity. \Cref{sec:constants} proves the rational inequality
needed for orientation.

\section{Voronoi intersection conditions for homeomorphism}\label{sec:prelim}
We write $v_i$ for sample sites and $p,q,r$ for general surface points.
The point $u$ is the distinguished center of a feature ball or sphere
section; $x,y,z$ denote ambient points. Indexed variants distinguish
several points of the same kind.

Write $B(x_0,R)$ for an open Euclidean ball and $\overline B(x_0,R)$ for
its closure. The medial axis $M$ is the closure of the set of points
having more than one nearest point on $\Sigma$. Thus
$\lfs(x)=\dist(x,M)$, and
\begin{equation}\label{eq:lipschitz}
 |\lfs(x)-\lfs(y)|\leq\norm{x-y}.
\end{equation}
The affine tangent plane is $T_p\Sigma=p+n_p^\perp$; the vector
tangent space is $n_p^\perp$.
For a unit vector $m$, write $P_m \zeta=\zeta-(\zeta\cdot m)m$ for linear
orthogonal projection onto $m^\perp$, oriented by $m$. Projection onto
the affine tangent plane is $\Pi_p(x)=p+P_{n_p}(x-p)$.
We use unit normals $n_p$ with a consistent inside/outside coorientation.
For disconnected or nested components, choose the bounded open set
$\Omega$ whose boundary is $\Sigma$, with membership determined by
the parity of the enclosing components, and point $n_p$ from $\Omega$
to its complement. This choice makes an oriented crossing from inside
to outside unambiguous. On each connected surface component, this
normal agrees with or is the reverse of its usual outward normal.

The ambient Voronoi cell of $v_i\in V$ is
\[
 \Vor v_i=\{x\in\R^3:\norm{x-v_i}\leq\norm{x-v_j}\ \text{for every }v_j\in V\}.
\]
It is a full-dimensional closed convex polyhedron. Its intersection
with $\Sigma$ is denoted $C_{v_i}$. For an ambient Voronoi face $F$, put
$f_F=F\cap\Sigma$. If $W$ is the set of sites whose Voronoi cells
contain $F$, its dual Delaunay face is $F^*=\operatorname{conv}W$.
The nonempty faces $f_F$ specify the restricted Delaunay subcomplex
$\RD=\{F^*:f_F\neq\varnothing\}$. We use this polyhedral definition
so that cospherical sites, and hence polygonal Delaunay faces, are
allowed. Interiors and boundaries of polyhedral faces are relative
to their affine hulls.

The Topological Ball Theorem of Edelsbrunner and
Shah~\cite{edelsbrunner-shah1997} reduces homeomorphism to the topology
of these intersections. In three dimensions, the required nonempty
intersections are disks for Voronoi cells, intervals for $2$-faces,
and single points for edges. The following surface version also
specifies how their interiors and boundaries fit together. Its proof
includes polygonal Delaunay faces.

\begin{proposition}[Surface topological ball criterion]\label{prop:ball}
Suppose every nonempty $f_F$ is a closed topological
$(\dim F-1)$-ball, and no ambient Voronoi vertex lies on $\Sigma$.
Suppose also that
\[
 \operatorname{int} f_F\subset\relint F,
 \qquad \bd f_F\subset\bd F,
\]
where the interior and boundary of $f_F$ are those of its ball
structure. Then $|\RD|$ is homeomorphic to $\Sigma$.
\end{proposition}
\begin{proof}
The open balls $\operatorname{int}f_F$ partition $\Sigma$.
Indeed, a point in $\relint F\cap\Sigma$ cannot be on $\bd f_F$;
conversely, an interior point of $f_F$ belongs to $\relint F$.
The boundary of each ball is the union of the balls obtained from
proper ambient faces of $F$. These balls therefore form a finite
regular CW decomposition of $\Sigma$.

For completeness, its face poset determines a triangulation: insert
one vertex in the interior of each closed cell, subdivide the boundary
using the lower-dimensional cells, and extend by coning. In dimension
two, this uses only a homeomorphism of a disk with a standard disk
and the radial extension of a boundary homeomorphism. The simplices
are precisely the chains of nonempty closed cells.

Voronoi--Delaunay duality reverses face inclusions. Thus the face poset
of $\RD$ is the opposite of this regular cell decomposition's face
poset. Reversing a chain does not change its abstract simplex. The
barycentric subdivision of $\RD$ and the preceding triangulation of
$\Sigma$ are consequently isomorphic. Their underlying spaces are
homeomorphic, as required.
\end{proof}

\section{Empty tangent balls and normal variation}\label{sec:balls}
The \emph{feature ball} at $u$ is $B(u,\lfs(u))$; its interior is
disjoint from the medial axis. Following Khoury and
Shewchuk~\cite[Lemma 5]{khoury-shewchuk2019}, choose
$0<L\leq\lfs(u)$ and a surface point $p$ inside $B(u,L)$.
The normal line at $p$ intersects $\partial B(u,L)$ in two points.
Center a ball at each intersection point, with radius equal to its
distance from $p$. These are the \emph{auxiliary tangent balls}:
their boundary spheres pass through $p$ and share the tangent plane
$T_p\Sigma$.

We first prove that their interiors are disjoint from $\Sigma$ by
following their centers along the normal line through $p$.
Their radii then control chord deviations and normal variation;
disjointness of opposite-side balls will later control chord rotation.
For background on earlier normal-variation estimates and their
correction, see Amenta and Dey~\cite{amenta-dey2014}.

\begin{lemma}[Continuation along a normal ray]\label{lem:normal-ray}
Let $U\subset\R^3\setminus M$ be open. Suppose a segment
$x(t)=p+t n_p$, with $p\in\Sigma$, starts at $t=0$ and remains in
$U$. Then $p$ is the unique nearest surface point to $x(t)$ throughout
the segment. At a limiting endpoint outside $U$, the corresponding
open tangent ball remains disjoint from $\Sigma$.
\end{lemma}
\begin{proof}
On $U$, the nearest-point map $\pi_\Sigma:U\to\Sigma$ is well-defined and
continuous. To verify continuity, take a convergent sequence of
arguments and a convergent subsequence of their nearest points;
compactness of $\Sigma$ and uniqueness at the limit identify the
subsequential limit, hence the full limit.

Let $d_\Omega$ be signed distance, negative on $\Omega$ and positive
outside. Fix an arbitrary point $x\in U$ and put $q=\pi_\Sigma(x)$.
Since $q$ minimizes squared distance to $x$ on $\Sigma$, the
derivative along every surface curve through $q$ vanishes. For every
tangent vector $\zeta$ at $q$, this gives
\[
 0=-2(x-q)\cdot \zeta.
\]
Thus $x-q$ is normal to the surface, so $x=q+s n_q$ for some
$s\in\R$ with $|s|=\dist(x,\Sigma)$.

If $x\ne q$, the open segment from $q$ to $x$ contains no surface
point: any such point would be closer to $x$ than $q$ is.
The segment therefore stays on one side of $\Sigma$.
Since $n_q$ points out of $\Omega$, a sufficiently short displacement
from $q$ in the positive normal direction lies outside $\Omega$,
and one in the negative direction lies inside. Consequently $x$ lies
outside when $s>0$ and inside when $s<0$, so $s=d_\Omega(x)$.
The same equality holds when $x=q$, with both sides zero.
We have proved the representation
\[
 x=\pi_\Sigma(x)+d_\Omega(x)n_{\pi_\Sigma(x)}\qquad(x\in U).
\]
The continuous map $\mathcal N(x)=(\pi_\Sigma(x),d_\Omega(x))$ from $U$ to
$\Sigma\times\R$ is therefore injective: its value $(q,s)$
determines $x=q+s n_q$ uniquely.
Invariance of domain, applied in manifold charts, says that $\mathcal N(U)$
is open~\cite[Theorem 2B.3]{hatcher2002}.

Now return to the prescribed path $x(t)=p+t n_p$ and consider
the set of parameters for which $\pi_\Sigma(x(t))=p$.
It contains $0$ and is closed by continuity. To prove that it is
also open, take a parameter $t$ in this set. Applying the representation
above at the point $x(t)$ gives $d_\Omega(x(t))=t$, hence $\mathcal N(x(t))=(p,t)$.
Openness of $\mathcal N(U)$ puts $(p,t')$ in $\mathcal N(U)$ for all sufficiently
close $t'$, and its unique preimage, by the same representation,
is $p+t'n_p=x(t')$. Thus $\pi_\Sigma(x(t'))=p$ as well.
Connectedness of the interval proves the assertion. Finally,
continuity of distance at an endpoint gives
$\dist(x(t),\Sigma)=|t|$ there as well, so the limiting open ball is empty.
\end{proof}

\begin{lemma}[Auxiliary tangent balls]\label{lem:auxiliary}
Let $u,p\in\Sigma$, $0<L\leq\lfs(u)$, $s=\norm{p-u}<L$, and $\delta=s/L$.
The normal line at $p$ intersects $\partial B(u,L)$ at
\[
 z_+=p+R_+n_p,\qquad z_-=p-R_-n_p,
 \qquad R_+,R_->0.
\]
The open balls $B(z_+,R_+)$ and $B(z_-,R_-)$ are disjoint from
$\Sigma$. Moreover,
\begin{align}
 R_+R_-&=L^2-s^2,
 &L(1-\delta^2)&\leq R_\pm\leq L,\label{eq:radii}\\
 |(p-u)\cdot n_u|&\leq\frac{s^2}{2L},
 &|(p-u)\cdot n_p|&\leq\frac{s^2}{2L}.\label{eq:chords}
\end{align}
\end{lemma}
\begin{proof}
Since $L\leq\lfs(u)$, the open ball $B(u,L)$ is disjoint from $M$.
Apply \cref{lem:normal-ray} along the normal segment from $p$ to
each of its two endpoints on $\partial B(u,L)$. The limiting open
balls are empty, even if an endpoint belongs to $M$.
The power-of-a-point identity gives $R_+R_-=L^2-s^2$.
Since $u$ lies outside both open balls, $R_\pm\leq\norm{z_\pm-u}=L$.
Combining the product identity with the upper bound $R_\mp\leq L$ gives
\[
 R_\pm=\frac{L^2-s^2}{R_\mp}
 \geq\frac{L^2-s^2}{L}=L(1-\delta^2),
\]
which is the lower bound in \eqref{eq:radii}.
Substituting $z_+=p+R_+n_p$ and $z_-=p-R_-n_p$ into the two
sphere equations $\norm{z_\pm-u}^2=L^2$, and using $\norm{n_p}=1$, gives
\begin{align*}
 s^2+2R_+(p-u)\cdot n_p+R_+^2&=L^2,\\
 s^2-2R_-(p-u)\cdot n_p+R_-^2&=L^2.
\end{align*}
Subtracting the second equation from the first and factoring the
difference of squares gives
\[
 2(R_++R_-)(p-u)\cdot n_p
 =R_-^2-R_+^2=(R_--R_+)(R_++R_-).
\]
Since $R_++R_->0$, division and rearrangement yield
\[
 (p-u)\cdot n_p=\frac{R_--R_+}{2}.
\]
Both radii lie in $[L(1-\delta^2),L]$, an interval of width
$L\delta^2=s^2/L$. Hence $|R_--R_+|\leq s^2/L$, proving the second
bound in \eqref{eq:chords}.

For the first bound, the same normal-ray argument at $u$ gives empty
balls of radius $L$ centered at $u+Ln_u$ and $u-Ln_u$.
Since $p\in\Sigma$, it lies outside both open balls. Expanding the
two squared-distance inequalities gives
\begin{align*}
 \norm{p-(u+Ln_u)}^2
 &=s^2-2L(p-u)\cdot n_u+L^2\geq L^2,\\
 \norm{p-(u-Ln_u)}^2
 &=s^2+2L(p-u)\cdot n_u+L^2\geq L^2.
\end{align*}
The first inequality bounds $(p-u)\cdot n_u$ above by $s^2/(2L)$;
the second bounds it below by $-s^2/(2L)$. Together they give
$|(p-u)\cdot n_u|\leq s^2/(2L)$, as required.
\end{proof}

The auxiliary tangent balls also control the angle between the surface
normals at $u$ and $p$.

\begin{lemma}[Normal variation; Khoury--Shewchuk]\label{lem:variation}
Under the assumptions of \cref{lem:auxiliary},
\begin{equation}\label{eq:normal}
 n_u\cdot n_p\geq\cn(\delta)
 :=1-\frac{\delta^2}{2\sqrt{1-\delta^2}}.
\end{equation}
More precisely, if $A=1-\delta^2$ and $\rho=R_+/L$ or $R_-/L$, then
\begin{equation}\label{eq:radius-normal}
 n_u\cdot n_p\geq d_A(\rho),\qquad
 d_A(\rho)=1+\frac{\rho+A/\rho}{2}-\frac{1+A}{\rho+A/\rho}.
\end{equation}
\end{lemma}
\begin{proof}
Rescale so $L=1$. Write $R=R_+$, $S=R_-$,
$h=(p-u)\cdot n_u$, and $c_{up}=n_u\cdot n_p$.
Each empty tangent ball lies wholly on the side of the surface
specified by its normal ray. Thus $B(z_+,R)$ and $B(u-n_u,1)$
are disjoint, as are $B(z_-,S)$ and $B(u+n_u,1)$.
Their center distances are at least $R+1$ and $S+1$, respectively.
Squaring these inequalities gives
\[
 h+Rc_{up}\geq\frac{R^2+2R-1}{2},\qquad
 -h+Sc_{up}\geq\frac{S^2+2S-1}{2}.
\]
Let $A=RS=1-\delta^2$ and $\sigma=R+S$. Adding these inequalities gives
\[
 c_{up}\geq1+\frac \sigma2-\frac{1+A}{\sigma}.
\]
Since $RS=A$, writing $\sigma=\rho+A/\rho$ proves
\eqref{eq:radius-normal}. The right-hand side increases with $\sigma>0$.
By the arithmetic--geometric
mean inequality, $\sigma\geq2\sqrt A$. Substitution gives
$c_{up}\geq1+(A-1)/(2\sqrt A)=\cn(\delta)$.
\end{proof}

Estimate \eqref{eq:normal} is the normal-variation bound of Khoury and
Shewchuk~\cite[Lemma 5]{khoury-shewchuk2019}. We include the derivation
to retain the sharper estimate \eqref{eq:radius-normal}, which uses the
tangent-ball radii. We use \eqref{eq:normal} to justify local projection
onto tangent planes, and \eqref{eq:radius-normal} to prove triangle
orientations in \cref{sec:orientation}.

Estimate \eqref{eq:normal} also supplies the regularity used later directly from
the feature-size hypothesis. Put $\rho=\inf_{q\in\Sigma}\lfs(q)>0$.
For $\norm{u-p}\leq\rho/2$, apply \eqref{eq:normal} with
$L=\rho$ and $\delta=\norm{u-p}/\rho$ to obtain
\begin{equation}\label{eq:lipschitz-normal}
 \norm{n_u-n_p}
 \leq\frac{\delta}{(1-\delta^2)^{1/4}}
 \leq\frac{\norm{u-p}}{\rho(3/4)^{1/4}}.
\end{equation}
Thus the normal field is locally Lipschitz. In a $C^1$ graph chart,
the gradient of the graph is a ratio of normal components with
denominator bounded away from zero; it is therefore locally Lipschitz
as well. The surface charts are $C^{1,1}$. The preceding arguments
used only the continuous normal field, so this regularity observation
introduces no extra hypothesis or circular dependence.

\section{Disk topology and star-shaped projections of restricted cells}\label{sec:cells}
To prove that a restricted cell projects to a star-shaped disk, we
construct a flow whose projection moves straight toward the site.
If the flow stays in the cell and converges to the site, it can also
be used to prove that distinct surface points have distinct projections.
The following lemma gives the projection criterion we will apply
to Voronoi cells.

\begin{lemma}[Radial-flow projection]\label{lem:flow}
Let $Q\subset\R^3$ be a closed convex polyhedron or a closed ball,
let $p\in\Sigma\cap\operatorname{int}Q$, and put $C=\Sigma\cap Q$.
Let $\Pi_p$ be orthogonal projection onto $T_p\Sigma$, and let
$N_p=p+\R n_p$. Suppose, for every $q\in C$, that
\begin{enumerate}
\item $n_p\cdot n_q>0$;
\item the unique point $\iota_p(q)=T_q\Sigma\cap N_p$ lies in
      $\operatorname{int}Q$;
\item $C\cap N_p=\{p\}$.
\end{enumerate}
Then $\Pi_p|_C$ is a homeomorphism onto a closed star-shaped disk.
Every open segment from $p$ to a point of $\Pi_p(C)$ lies in
$\operatorname{int}\Pi_p(C)$, and
$\bd_\Sigma C=\Sigma\cap\bd Q$.
\end{lemma}
\begin{proof}
Define a tangent vector field on a surface neighborhood of $C$ by
\begin{equation}\label{eq:flow}
 X(q)=\iota_p(q)-q,
 \qquad
 \iota_p(q)=p+\frac{(q-p)\cdot n_q}{n_p\cdot n_q}\,n_p.
\end{equation}
The field is locally Lipschitz, including for a $C^{1,1}$ surface,
because the denominator is positive on the compact set $C$.
Consequently the equation $q'(\tau)=X(q(\tau))$ has unique local
solutions on $\Sigma$.

The field points strictly into $Q$ at every point of $C\cap\bd Q$.
For a polyhedron, an active defining halfspace $\zeta\cdot q\leq b$
satisfies $\zeta\cdot q=b$. Along a solution through this boundary point,
the derivative of its constraint is
\[
 \frac{d}{d\tau}(\zeta\cdot q-b)
 =\zeta\cdot X(q)=\zeta\cdot \iota_p(q)-b<0,
\]
because $\iota_p(q)\in\operatorname{int}Q$. This holds for every active
halfspace, including at edges and corners. For a ball centered at $x_0$
of radius $R$, at a boundary point,
\[
 \frac12\frac{d}{d\tau}\norm{q-x_0}^2
 =(q-x_0)\cdot X(q)
 \leq R\norm{\iota_p(q)-x_0}-R^2<0.
\]
Thus a solution starting on the boundary immediately makes every active
constraint strict and enters the interior. A solution in the interior
cannot first reach the boundary: a constraint reaching zero from
negative values would have a nonnegative derivative at that first
contact, contradicting the strict inequalities above. Hence solutions
remain in $C$, and their positive-time points lie in
$\operatorname{int}Q$. Compactness of $C$ then lets us continue each
solution for all nonnegative time.

Write $z(\tau)=\Pi_p(q(\tau))$ for the projected solution. Since
$\Pi_p(\iota_p(q))=p$, its velocity is $z'(\tau)=p-z(\tau)$. Solving this
equation gives
\begin{equation}\label{eq:radial-contraction}
 \Pi_p(q(\tau))=p+\exp(-\tau)(\Pi_p(q(0))-p).
\end{equation}
In particular, $\Pi_p(q(\tau))\to p$. For any sequence of times tending
to infinity, compactness of $C$ gives a subsequence along which the
surface points converge to some $r\in C$. Continuity of $\Pi_p$ gives
$\Pi_p(r)=p$, so $r\in C\cap N_p=\{p\}$. Every such limit is therefore
$p$, and compactness implies $q(\tau)\to p$.

The projection is locally a diffeomorphism near every point of $C$:
since $n_p\cdot n_q>0$, the projection direction $n_p$ is not tangent
to $\Sigma$ at $q$, so the differential of $\Pi_p$ on $n_q^\perp$ is
invertible. Now suppose two initial points $q_1,q_2\in C$ have the
same projection, and let $q_1(\tau),q_2(\tau)$ be their solutions.
Equation~\eqref{eq:radial-contraction} makes their projections equal
for every $\tau\geq0$. Both solutions converge to $p$, so at some
finite time $T$ they lie in the same neighborhood of $p$ on which
$\Pi_p$ is injective. Thus $q_1(T)=q_2(T)$.
The reversed curves $\tau\mapsto q_i(T-\tau)$ solve the equation
with vector field $-X$ and have the same initial point. Uniqueness
makes them agree on $[0,T]$, hence $q_1=q_2$. Thus $\Pi_p|_C$ is
injective, and compactness makes it a homeomorphism onto its image.

Equation~\eqref{eq:radial-contraction} fills every radial segment in
the image; its points other than the outer endpoint are interior
points, because positive-time solutions lie in $\operatorname{int}Q$
and $\Pi_p$ is a local diffeomorphism. Also $p$ has a planar neighborhood
in the image. For each unit planar direction $\widehat d$, let $\rho(\widehat d)$
be the largest radius in $\Pi_p(C)$ on that ray. This is positive and finite.
Compactness gives upper semicontinuity of $\rho$, and the interior
property of every shorter radius gives lower semicontinuity.
Hence $\rho$ is continuous, and radial scaling by $\rho$ is a
homeomorphism from a closed disk to $\Pi_p(C)$.

Finally, a point of $C\cap\operatorname{int}Q$ is interior in $C$.
At a point of $C\cap\bd Q$, the reverse vector field exits at least
one active supporting halfspace (or exits the ball), so that point
is not interior in $C$. Since $C$ is closed in $\Sigma$, its boundary
is precisely $\Sigma\cap\bd Q$. Since $\Pi_p$ is locally a diffeomorphism
along $C$, this boundary agrees with the intrinsic boundary of the
closed disk just constructed.
\end{proof}

We now apply the flow lemma to a Voronoi cell. The main task is to
show that each tangent plane intersects the site's normal line inside
the cell. Empty tangent balls give an interval on that line contained
in the cell, and normal variation places each intercept in this interval.

\begin{proof}[Proof of \cref{thm:cells-intro}]
Fix $v_i\in V$. We will apply \cref{lem:flow} with anchor $p=v_i$
and convex region $Q=\Vor v_i$. Write $L_{v_i}=\lfs(v_i)$ and
consider the open normal segment
\[
 I_{v_i}=(v_i-L_{v_i}n_{v_i},\ v_i+L_{v_i}n_{v_i}).
\]
The two endpoint balls of radius $L_{v_i}$ are empty of surface points,
so both endpoints of the segment belong to $\Vor v_i$. Each Voronoi
halfspace inequality is strict at $v_i$ and holds at both endpoints;
by affinity it is strict throughout $I_{v_i}$. Hence
$I_{v_i}\subset\operatorname{int}(\Vor v_i)$.
Moreover $I_{v_i}\cap\Sigma=\{v_i\}$ by the empty balls.

For $q\in C_{v_i}$, put $L_q=\lfs(q)$ and $s=\norm{q-v_i}$.
The sample condition gives $s\leq\eps L_q$. Since $\cn$ decreases on
$(0,1)$, \cref{lem:variation} gives
\begin{equation}\label{eq:cell-normal}
 n_{v_i}\cdot n_q\geq\cn(2/3)
 =1-\frac{2}{3\sqrt5}>\frac7{10}.
\end{equation}
Here $2/(3\sqrt5)<3/10$ because both sides are positive and their
squares satisfy $9/100-4/45=1/900>0$.
The empty radius-$L_q$ tangent balls at $q$ imply
$|(q-v_i)\cdot n_q|\leq s^2/(2L_q)$. Therefore, writing
$\iota_{v_i}(q)=v_i+\lambda n_{v_i}$, and using \eqref{eq:lipschitz},
\begin{equation}\label{eq:cell-intercept}
 |\lambda|
 \leq\frac{s^2}{2L_q(n_{v_i}\cdot n_q)}
 <\frac{\eps^2 L_q}{2(7/10)}
 \leq\frac{\eps^2}{2(7/10)(1-\eps)}L_{v_i}
 \leq\frac{20}{21}L_{v_i}<L_{v_i}
\end{equation}
when $q\ne v_i$; the conclusion is immediate at $q=v_i$.
Thus $\iota_{v_i}(q)\in I_{v_i}\subset\operatorname{int}(\Vor v_i)$.
If $q$ itself belongs to $N_{v_i}$, then $q=\iota_{v_i}(q)\in I_{v_i}$, so $q=v_i$.
All assumptions of \cref{lem:flow} hold, proving the disk, projection,
and boundary claims.

At a point $q$ on a Voronoi $2$-face incident to $\Vor v_i$, the vector
$X(q)\in n_q^\perp$ points strictly into its supporting halfspace.
Thus $T_q\Sigma$ is not the plane of that face, proving transversality.
\end{proof}

We will also need a consequence of the disk structure: each surface
component has at least three sites. In \cref{sec:global}, this will
rule out a closed-loop intersection shared by just two cells.

\begin{corollary}\label{cor:three-sites}
For $\eps\leq2/3$, restricted-cell interiors are pairwise disjoint,
each cell lies in its site's connected surface component, and every
connected component of $\Sigma$ contains at least three sites.
\end{corollary}
\begin{proof}
The interior of $C_{v_i}$ lies in $\operatorname{int}(\Vor v_i)$ by the
boundary assertion just proved. Ambient Voronoi-cell interiors are
disjoint. Connectedness of $C_{v_i}$ proves the component assertion.
On any compact embedded surface component, the oriented Gauss map
attains every unit direction: use a supporting plane at a maximum
or minimum of the corresponding linear height function, according
to the component's coorientation. If the component had at most two
sites, choose a unit vector perpendicular to their normals and attain
it as $n_q$ at some point of that component. A nearest site to $q$
must lie on the same component, because its cell is connected and
contains both points. This contradicts \eqref{eq:cell-normal}.
\end{proof}

\section{Consistent triangle orientations on sphere sections}\label{sec:orientation}
Our goal is to orient every triangle on a small sphere section
consistently with the surface normals at its vertices and at the sphere
center. A triangle formed by three sites incident to a Voronoi edge has
its normal parallel to that edge. Consistent triangle orientations
therefore let us choose a fixed direction along each edge in which every
surface crossing is outward. In \cref{sec:global}, we use this crossing
rule to prove that a Voronoi edge intersects the surface at most once
and that the intersection of a Voronoi $2$-face with the surface is
connected. Together with the cell disks from \cref{thm:cells-intro},
these properties establish the restricted Delaunay homeomorphism.

We first establish the section's topology, then control the rotation
of projected chords from each vertex. An open half-plane bounds their
angular range, so increasing chord angle gives the desired signs.

\begin{theorem}[Direct triangle orientations]\label{thm:orientation}
Let $u\in\Sigma$ and $0<s\leq(317/500)\lfs(u)$.
Then $D=\Sigma\cap\overline B(u,s)$ is a closed disk and
$\Gamma=\Sigma\cap\partial B(u,s)$ is its regular simple closed boundary.
Give $\Gamma$ its positive boundary orientation. For three distinct
points $p,q,r\in\Gamma$ in that cyclic order, the vector
\[
 N=(q-p)\times(r-p)
\]
satisfies
\[
 N\cdot n_u>0,\qquad N\cdot n_p>0,\qquad
 N\cdot n_q>0,\qquad N\cdot n_r>0.
\]
In particular, the three points are noncollinear.
\end{theorem}

\subsection{Tangent-ball and normal bounds on sphere sections}\label{sec:normalization}
Fix
\begin{equation}\label{eq:constants}
 e=\frac{317}{500},\qquad b=e^2=\frac{100489}{250000},\qquad
 a=1-b=\frac{149511}{250000},\qquad c=\frac{37}{50}.
\end{equation}
For a section of radius $s\leq e\lfs(u)$, choose $L=s/e\leq\lfs(u)$,
translate $u$ to the origin, and divide all lengths by $L$.
The section radius is now exactly $e$, and $B(0,1)$ avoids the medial
axis. This is why \cref{lem:auxiliary} allows any $L\leq\lfs(u)$.
Write $D=\Sigma\cap\overline B(0,e)$ and
$\Gamma=\Sigma\cap\partial B(0,e)$ in these coordinates.

\begin{figure}[htbp]
\centering
\input{figures/auxiliary-balls.tex}
\caption{The normalized tangent-ball construction, shown in a plane
containing $0$ and the normal line at $q$. Left: $q$ lies on the
radius-$e$ sphere (blue dashed circle), and the normal line intersects
the unit sphere at $z_-$ and $z_+$. Right: the balls centered at these
intersections, with radii $R_\pm=\norm{z_\pm-q}$, are empty of surface
points and tangent to $\Sigma$ at $q$. The black curve represents the
surface in this plane; the unit sphere is dashed in the right panel.}
\label{fig:auxiliary-balls}
\end{figure}
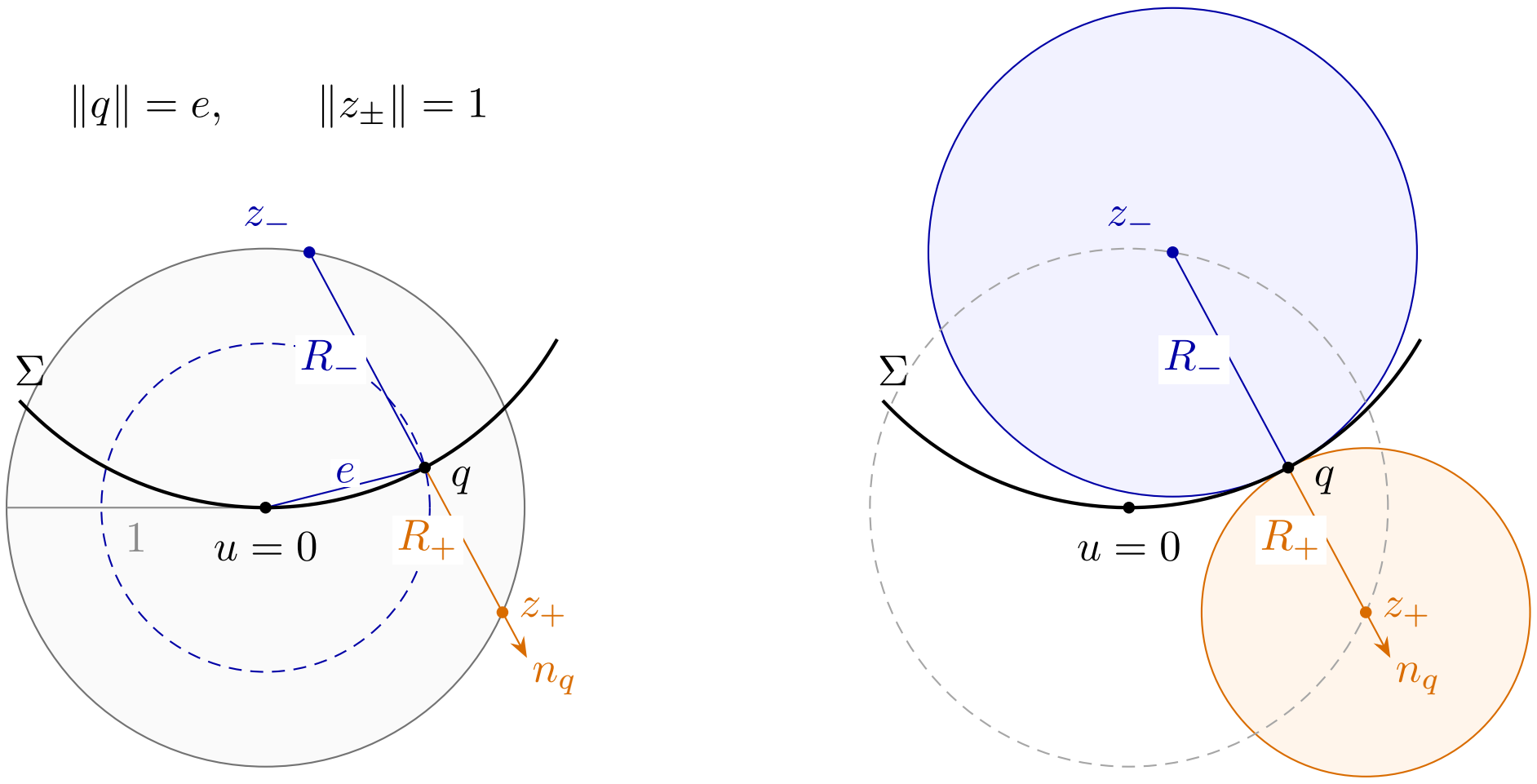

For $q\in\Gamma$, \cref{lem:auxiliary} gives empty tangent balls
centered at $z_+(q)=q+R_+(q)n_q$ and $z_-(q)=q-R_-(q)n_q$, with
\begin{equation}\label{eq:radial}
 R_+R_-=a,\qquad a\leq R_\pm\leq1,\qquad
 q\cdot n_q=\frac{R_--R_+}{2}.
\end{equation}
The construction is illustrated in \cref{fig:auxiliary-balls}.

The chord bounds become
\begin{equation}\label{eq:height}
 |q\cdot n_q|\leq b/2,\qquad |q\cdot n_u|\leq b/2.
\end{equation}
By \cref{lem:variation}, for $\rho=R_+(q)$ or $R_-(q)$,
\begin{equation}\label{eq:normal-bound}
 n_u\cdot n_q\geq d_a(\rho)\geq c_0(e)>c,
 \qquad d_a(\rho)=1+\frac{\rho+a/\rho}{2}-\frac{1+a}{\rho+a/\rho}.
\end{equation}
The uniform last bound holds throughout $D$. The strict inequality
$c_0(e)>c$ follows from
\[
 4(1-c)^2a-b^2=\frac{8904479}{62500000000}>0.
\]

Two consequences will be useful. For any $p,q\in\Gamma$,
\begin{equation}\label{eq:normal-pair}
 n_p\cdot n_q\geq
 \frac{(d_a(R_+(p))+d_a(R_-(q)))^2}{2}-1
 >2c^2-1=\frac{119}{1250}>0.
\end{equation}
To obtain the first inequality, put $\underline c_p=d_a(R_+(p))$ and
$\underline c_q=d_a(R_-(q))$, and decompose the normals as
\[
 n_p=c_{up} n_u+\zeta_p,\qquad n_q=c_{uq} n_u+\zeta_q,
 \qquad \zeta_p,\zeta_q\perp n_u.
\]
By \eqref{eq:normal-bound}, $c_{up}\geq \underline c_p>0$ and $c_{uq}\geq \underline c_q>0$.
Since the normals are unit vectors, their perpendicular components
satisfy $\norm{\zeta_p}^2=1-c_{up}^2\leq1-\underline c_p^2$ and
$\norm{\zeta_q}^2=1-c_{uq}^2\leq1-\underline c_q^2$. Cauchy--Schwarz therefore gives
\[
 n_p\cdot n_q=c_{up}c_{uq}+\zeta_p\cdot\zeta_q
 \geq \underline c_p\underline c_q-\sqrt{(1-\underline c_p^2)(1-\underline c_q^2)}.
\]
The arithmetic--geometric mean inequality, applied to $1-\underline c_p^2$ and
$1-\underline c_q^2$, gives
\[
 \sqrt{(1-\underline c_p^2)(1-\underline c_q^2)}
 \leq\frac{(1-\underline c_p^2)+(1-\underline c_q^2)}2
 =1-\frac{\underline c_p^2+\underline c_q^2}{2}.
\]
Substitution yields
$n_p\cdot n_q\geq \underline c_p\underline c_q-1+(\underline c_p^2+\underline c_q^2)/2=(\underline c_p+\underline c_q)^2/2-1$.
Since $\underline c_p,\underline c_q>c$, the remaining inequalities in
\eqref{eq:normal-pair} follow.

Next let $d=q-p$ and $\Lambda=\norm d^2$. Since $q\in\Sigma$, it lies
outside both empty tangent balls at $p$. Expanding the corresponding
squared-distance inequalities gives
\begin{align*}
 0&\leq\norm{q-z_+(p)}^2-R_+(p)^2
   =\Lambda-2R_+(p)\,d\cdot n_p,\\
 0&\leq\norm{q-z_-(p)}^2-R_-(p)^2
   =\Lambda+2R_-(p)\,d\cdot n_p.
\end{align*}
Thus $-\Lambda/(2R_-(p))\leq d\cdot n_p\leq \Lambda/(2R_+(p))$.
Using $R_\pm(p)\geq a$ gives the first bound below. Exchanging $p$
and $q$ replaces $d$ by $-d$ and gives the second:
\begin{equation}\label{eq:chord-bounds}
 |d\cdot n_p|\leq\frac \Lambda{2a},\qquad
 |d\cdot n_q|\leq\frac \Lambda{2a}.
\end{equation}

\subsection{Sphere sections bound disks}
We establish cyclic order before comparing the chords. Positive normal
components give injectivity of the central tangent-plane projection;
the winding of its boundary then identifies the section as one curve.

\begin{lemma}[The section bounds a disk]\label{lem:disk}
The normalized set $D=\Sigma\cap\overline B(0,e)$ is a closed disk,
and its boundary $\Gamma$ is a regular simple closed curve.
Projection onto $n_u^\perp$ is an orientation-preserving homeomorphism
on $D$. At $q\in\Gamma$, its positively oriented unit tangent is
\begin{equation}\label{eq:tangent}
 T_q=\frac{n_q\times q}{e h_q},\qquad
 h_q=\sqrt{1-(q\cdot n_q/e)^2}>0.
\end{equation}
\end{lemma}
\begin{proof}
Write $P=P_{n_u}$ for projection onto the central tangent plane.
The height bound gives $|q\cdot n_q|\leq e^2/2<e$, so the surface
and section sphere intersect transversely. Thus $D$ is a compact surface
with boundary $\Gamma$. Its projection is a local orientation-preserving
diffeomorphism because $n_q\cdot n_u>c>0$ throughout $D$.

To prove global injectivity, suppose two distinct points of $D$ have
the same projection. They lie on a line parallel to $n_u$, which we
orient in the direction $n_u$. At every intersection with $D$,
$n_q\cdot n_u>0$ makes the crossing transverse and directed from
$\Omega$ to its complement. These intersections are isolated and form
a compact set, so there are finitely many. Choose two successive ones.
The segment between them lies in the ball by convexity. After the
first outward crossing the line lies outside $\Omega$; to cross outward
again, it would have to enter $\Omega$ somewhere before the second
crossing. This contradicts successiveness. Hence $P$ is injective.
Compactness now makes $P$ a homeomorphism from $D$ onto the compact
planar surface $D_{\mathrm{proj}}=P(D)$, with $\partial D_{\mathrm{proj}}=P(\Gamma)$.
The boundary orientations correspond under $P$.
Since $0$ is interior to $D$ and $P$ is locally a diffeomorphism there,
$0$ is interior to $D_{\mathrm{proj}}$.

We next verify the orientation in \eqref{eq:tangent}. The component
of the radial vector $q$ tangent to the surface is
$q-(q\cdot n_q)n_q$. It points toward increasing distance from the
origin, hence outward from $D$, and its length is
$\sqrt{e^2-(q\cdot n_q)^2}=e h_q$. Thus
\[
 \nu_q=\frac{q-(q\cdot n_q)n_q}{e h_q}
\]
is the outward unit conormal: it is tangent to the surface and
perpendicular to its boundary. The positive boundary tangent is
$n_q\times\nu_q$, because the ordered pair $(\nu_q,T_q)$ has normal
$n_q$. Consequently $T_q=(n_q\times q)/(e h_q)$, as claimed.

Parametrize a boundary component positively by surface arclength
$\ell$, and write $z(\ell)=P(q(\ell))$. Then $z'(\ell)=P T_q$.
The projected boundary avoids the origin: $P(q)=P(0)$ would imply
$q=0$ by injectivity, whereas $\norm q=e$ on $\Gamma$.
For a continuous choice of polar angle $\theta(\ell)$ in the plane
oriented by $n_u$,
\[
 \frac{d\theta}{d\ell}
 =\frac{n_u\cdot(z\times P T_q)}{\norm z^2}.
\]
Removing components parallel to $n_u$ does not change the numerator,
so $n_u\cdot(z\times P T_q)=n_u\cdot(q\times T_q)$.
The identity $q\times(n_q\times q)=e^2n_q-(q\cdot n_q)q$ then gives
\[
 n_u\cdot(z\times P T_q)
 =\frac{e^2(n_u\cdot n_q)-(q\cdot n_q)(q\cdot n_u)}{e h_q}
 >\frac e{h_q}(c-e^2/4)>0.
\]
Here \eqref{eq:normal-bound} gives $n_u\cdot n_q>c$, while
\eqref{eq:height} bounds the absolute value of the product in the
numerator by $e^4/4$. Hence $d\theta/d\ell>0$ along every positively
oriented projected boundary component. For a component $J$ of
$\partial D_{\mathrm{proj}}$, the total angle change after one positive traversal is
$2\pi k_J$ for an integer $k_J$, because the curve returns to its
starting point. Strict increase makes this winding number positive.

To compute the sum of these winding numbers, choose positively
oriented orthonormal coordinates $(s_1,s_2)$ in the projection plane
and consider the angular one-form
\[
 \omega=\frac{s_1\,ds_2-s_2\,ds_1}{s_1^2+s_2^2}.
\]
Away from the origin it is locally the differential of polar angle,
so $d\omega=0$, and $\int_J\omega=2\pi k_J$.
Choose a small closed planar disk $K$ centered at $0$ and contained
in $\operatorname{int}D_{\mathrm{proj}}$. Stokes' theorem on
$D_{\mathrm{proj}}\setminus\operatorname{int}K$ gives
\[
 0=\int_{\partial(D_{\mathrm{proj}}\setminus\operatorname{int}K)}\omega
  =\int_{\partial D_{\mathrm{proj}}}\omega-\int_{\partial K}\omega
  =\int_{\partial D_{\mathrm{proj}}}\omega-2\pi.
\]
Here $\partial K$ is oriented counterclockwise; it enters with a minus
sign because it is an inner boundary of the region to which Stokes'
theorem is applied. Therefore $\sum_J k_J=1$. Since every $k_J$ is
a positive integer, $\partial D_{\mathrm{proj}}$ has exactly one component.

Every connected component of $D_{\mathrm{proj}}$ has nonempty boundary: a component
without boundary would be both open in the plane and compact.
Thus $D_{\mathrm{proj}}$ is connected and has a single simple closed boundary curve.
The Jordan--Schoenflies theorem identifies $D_{\mathrm{proj}}$ as a closed disk.
The homeomorphism $P$ gives the same conclusion for $D$, and its
boundary $\Gamma$ is a single regular simple closed curve.
\end{proof}

\subsection{Triangle orientations from increasing chord angles}\label{sec:rotation}
The following elementary criterion is the link between the geometry
and the triangle statement. It concerns the chords from one chosen
vertex, so it can be applied separately at each triangle vertex.

\begin{lemma}[Chord-angle criterion]\label{lem:angle}
Let $p$ be a point on an oriented regular simple closed curve $\Gamma$,
write $T_q$ for its positively oriented unit tangent at $q$, and let $m$
be a unit vector. Suppose that all projected chords
$P_m(q-p)$, $q\in\Gamma\setminus\{p\}$, lie in one open half-plane
bounded by a line through the origin. Suppose also that
\begin{equation}\label{eq:rotation-condition}
 m\cdot((q-p)\times T_q)>0\qquad(q\ne p).
\end{equation}
For $p,q_1,q_2$ in positive cyclic order,
$m\cdot((q_1-p)\times(q_2-p))>0$.
\end{lemma}
\begin{proof}
On the curve cut open at $p$, the nonzero projected chord has a
continuous argument $\theta$ in a fixed interval of length $\pi$.
For arclength parameter $\ell$,
\[
 \frac{d\theta}{d\ell}
 =\frac{m\cdot((q-p)\times T_q)}{\norm{P_m(q-p)}^2}>0.
\]
Hence $0<\theta(q_2)-\theta(q_1)<\pi$. The projected triangle determinant
is the product of the two chord lengths and the sine of this difference,
and is positive.
\end{proof}

\begin{lemma}[A half-plane at a vertex]\label{lem:halfplane}
For $p\in\Gamma$, the projected chords $P_{n_p}(q-p)$ with
$q\in\Gamma\setminus\{p\}$ lie in one open half-plane bounded by a line
through the origin.
\end{lemma}
\begin{proof}
Put $m=n_p$ and $z_p=P_m p$, which is nonzero by
$|p\cdot m|\leq b/2<e$. For $q\ne p$ and $d=q-p$,
the equal-radius identity $d\cdot p=-\norm d^2/2$ gives
\[
 (P_m d)\cdot z_p
 =-\frac{\norm d^2}{2}-(d\cdot m)(p\cdot m)
 \leq-\frac{\norm d^2}{2}\left(1-\frac b{2a}\right)<0,
\]
using \eqref{eq:height} and \eqref{eq:chord-bounds}. The last factor is
$198533/299022>0$.
\end{proof}

For any unit vector $m$, fix distinct $p,q\in\Gamma$ and put
\begin{equation}\label{eq:secant}
 d=q-p,\qquad \Lambda=\norm d^2,\qquad
 n=n_q,\qquad \alpha=\frac{2d\cdot n}{\Lambda},\qquad
 I_m=m\cdot(n-\alpha q).
\end{equation}
The vector triple-product identity and $d\cdot q=\Lambda/2$ give
\begin{equation}\label{eq:determinant}
 m\cdot(d\times T_q)=\frac \Lambda{2e h_q}I_m.
\end{equation}
Thus the remaining issue is positivity of $I_{n_p}$.

\begin{figure}[t]
\centering
\input{figures/chord-rotation.tex}
\caption{In the projection plane at a fixed vertex, the chords lie in an
open half-plane. Their arguments increase as the other endpoint moves
positively around the section. For vertices $q_1$ and $q_2$ encountered in
that order after $p$, the angle swept between their projected chords lies
strictly between $0$ and $\pi$, giving positive oriented triangle area.}
\label{fig:chords}
\end{figure}
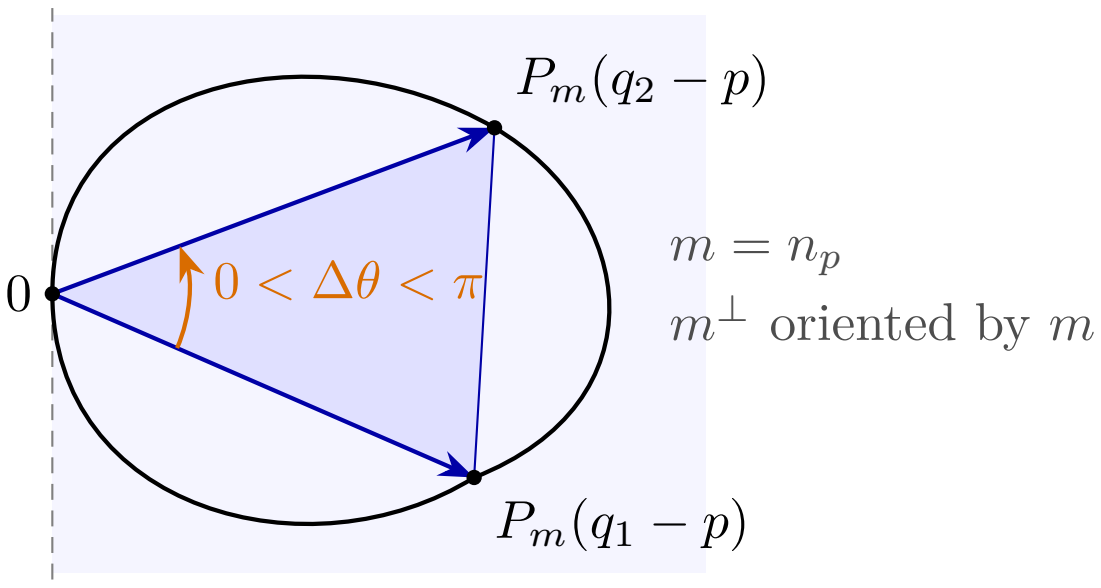

\subsection{A rational criterion for positive chord rotation}\label{sec:comparison}
We now prove inequality \eqref{eq:rotation-condition}, which was assumed
in \cref{lem:angle}, for $m=n_p$. Equation \eqref{eq:determinant}
expresses its left-hand side as $\Lambda I_m/(2e h_q)$. Since the factor
$\Lambda/(2e h_q)$ is positive, the required inequality is equivalent to
$I_{n_p}>0$. Opposite-side
balls at the anchor and the moving point relate the two normals to the
chord. A projection onto the span of the radial vector and the moving
normal then bounds the chord length with its direction retained.

\begin{lemma}[A rational sufficient condition]\label{lem:rational}
For $R,S\in[a,1]$ and $\chi\in[0,1]$, define
\begin{align}
 C_a(R,S)&=\frac{(d_a(R)+d_a(S))^2}{2}-1,\label{eq:Clower}\\
 L_a(S,\chi)&=(1-\chi)S^2+a\chi+b\chi^2,\qquad b=1-a,\label{eq:L}\\
 G_a(S)&=4bS^2-(S^2-a)^2,\label{eq:G}\\
 F_a(R,S,\chi)&=(1-\chi)C_a(R,S)
  +\chi\left(1-\frac{a-R^2}{2RS}\right)
  -\frac{G_a(S)\chi(1-\chi)}{2RSL_a(S,\chi)}.\label{eq:F}
\end{align}
If $F_a>0$ on this box, then $I_{n_p}>0$ for every distinct
$p,q\in\Gamma$.
\end{lemma}
\begin{proof}
Write $m=n_p$, $n=n_q$, $c_{pq}=m\cdot n$, $a_q=d\cdot n$,
$a_p=d\cdot m$, and $H_p=p\cdot m$. If $\alpha=0$, then
$I_m=c_{pq}>0$ by \eqref{eq:normal-pair}. If $\alpha<0$, reverse all
surface normals, which leaves $I_m$ unchanged and interchanges the
inside and outside radii. It therefore suffices to consider $\alpha>0$.

Let $R=R_+(p)$ and $S=R_-(q)$, and put $\chi=\alpha S$.
Excluding $p$ from $B(q-Sn,S)$ gives $\Lambda-2Sa_q\geq0$, so $0<\chi\leq1$.
The opposite-side balls $B(p+Rm,R)$ and $B(q-Sn,S)$ are disjoint.
Squaring the distance between their centers gives
\[
 \Lambda-2Sa_q-2Ra_p+2RS(c_{pq}-1)\geq0,
 \qquad
 a_p\leq S(c_{pq}-1)+\frac \Lambda{2R}(1-\chi).
\]
Since $q\cdot m=H_p+a_p$, we obtain
\begin{equation}\label{eq:pair-bound}
 I_m=c_{pq}-\alpha(H_p+a_p)
 \geq(1-\chi)c_{pq}+\chi\left(1-\frac{H_p}{S}\right)
       -\frac \Lambda{2RS}\chi(1-\chi).
\end{equation}
Here $H_p=(a-R^2)/(2R)$ and $c_{pq}\geq C_a(R,S)$ by
\eqref{eq:radial} and \eqref{eq:normal-pair}.

We next bound $\Lambda$ using its dependence on $n$ and $q$.
Put $H_q=q\cdot n=(S^2-a)/(2S)$. The scalar products
$d\cdot q=\Lambda/2$ and $d\cdot n=\alpha \Lambda/2$, followed by orthogonal
projection onto $\operatorname{span}\{q,n\}$, imply
\[
 \Lambda\geq\frac{\Lambda^2}{4}
 \frac{1-2H_q\alpha+b\alpha^2}{b-H_q^2}.
\]
The denominator $b-H_q^2$ is positive by $|H_q|\leq b/2<\sqrt b$.
Consequently
\begin{equation}\label{eq:Qbound}
 \Lambda\leq\frac{4(b-H_q^2)}{1-2H_q\alpha+b\alpha^2}
 =\frac{G_a(S)}{L_a(S,\chi)}.
\end{equation}
The equality uses $\alpha=\chi/S$ and $S^2-2SH_q=a$.
The denominator in \eqref{eq:L} is strictly positive on the entire box.
Substitution in \eqref{eq:pair-bound}, where $\chi(1-\chi)\geq0$, gives
$I_m\geq F_a(R,S,\chi)>0$.
\end{proof}

The two-vector projection in \eqref{eq:Qbound} is useful because
the worst allowed chord length and the worst allowed normal direction
cannot be chosen independently. Replacing $\Lambda$ simply by $4e^2$ loses
this information. Replacing the radii by their common lower bound
loses a second dependence. The three variables in \eqref{eq:F}
retain both while leaving a rational inequality that can be proved
algebraically.

\subsection{Agreement with vertex and center normals}\label{sec:complete}
The positivity result in \cref{lem:positivity}, together with
\cref{lem:rational,eq:determinant}, gives positive chord
rotation in the tangent plane at the anchor $p$.
Together with the half-plane property, this gives the three vertex
normal signs. For the normal at the sphere center, positive chord
rotation follows directly from the normal and chord bounds established
in \cref{sec:normalization}.

\begin{proof}[Proof of \cref{thm:orientation}]
The normalization following \eqref{eq:constants} is valid for every
radius in the statement. \Cref{lem:disk} supplies the disk, the curve,
and its positive orientation. For a fixed $p\in\Gamma$,
\cref{lem:rational,lem:positivity} prove $I_{n_p}>0$.
Equation \eqref{eq:determinant} and \cref{lem:halfplane} verify the
hypotheses of \cref{lem:angle}. Applying it with endpoints
$q_1=q$ and $q_2=r$ proves $N\cdot n_p>0$. Applying the same argument with $q$
and $r$ as the anchor proves the other two vertex signs; cyclically
permuting the vertices leaves $N$ unchanged.

For the central normal, \eqref{eq:chord-bounds} gives
$|\alpha|\leq1/a$. Thus for any distinct $p,q\in\Gamma$,
\[
 I_{n_u}=n_u\cdot n_q-\alpha(q\cdot n_u)
 >c-\frac b{2a}
 =\frac{1509841}{3737775}>0.
\]
By \eqref{eq:determinant}, this proves positive central-plane chord
rotation for every ordered pair. To obtain the half-plane condition
at a fixed $p$, interchange the two points in that inequality:
\[
 n_u\cdot((p-q)\times T_p)
 =n_u\cdot(T_p\times(q-p))>0\qquad(q\ne p).
\]
These are precisely the strict half-plane inequalities bounded by the
projected tangent line at $p$. That projected tangent is nonzero,
since $n_p\cdot n_u>0$. \Cref{lem:angle} now gives $N\cdot n_u>0$.
\end{proof}

The theorem applies to every triple on the section. At a restricted
Voronoi vertex, the sites are nearest sites, so the sampling condition
supplies precisely the required bound on the section radius.

\section{Unique restricted vertices and connected restricted edges}\label{sec:global}
Assume now that $V$ is an $e$-sample with $e=317/500$.
The cell conclusions
of \cref{thm:cells-intro,cor:three-sites} are available since $e<2/3$.
We use the orientation rule to complete the remaining intersection
conditions from \cref{prop:ball}.

First consider an ambient Voronoi edge. Its direction is normal to
a triangle of its incident sites. \Cref{thm:orientation} lets us orient
that direction using one fixed site normal, and then every surface
crossing has the same sign. Since successive crossings of a closed
surface alternate between entering and leaving, there can be at most one.

\begin{lemma}[Unique oriented line crossings]\label{lem:vertices}
For any three distinct sites $v_1,v_2,v_3$, the intersection
\[
 G=\Vor v_1\cap\Vor v_2\cap\Vor v_3
\]
contains at most one point of $\Sigma$. At any such point, the line
equidistant from the three sites is transverse to $\Sigma$.
In particular, every ambient Voronoi edge intersects $\Sigma$ in at most
one point, and every such intersection is transverse.
\end{lemma}
\begin{proof}
If three distinct sites are collinear, no point is equidistant from
all three: the perpendicular bisectors of consecutive pairs are
distinct parallel planes. Otherwise their equidistant locus is a
line $\ell_{\mathrm{eq}}$ normal to their triangle, and $G$ is a convex subset of
$\ell_{\mathrm{eq}}$. At $u\in G\cap\Sigma$, the three sites are nearest sites,
so their common distance is at most $e\lfs(u)$.
At each such $u$, apply \cref{thm:orientation} with $p,q,r$ equal
to the three sites in their positive cyclic order on the section
centered at $u$. The line direction $N$ chosen to satisfy
$N\cdot n_{v_1}>0$ also satisfies $N\cdot n_u>0$.
The choice of $N$ is independent of $u$. Thus every intersection
with $\Sigma$ crosses from $\Omega$ to its complement in this
fixed direction, and every intersection is transverse.

The intersection $G\cap\Sigma$ is compact and consists of isolated
points, hence is finite. If it contained two successive points, the
segment between them would lie in $G$ by convexity. Along this
segment, two successive transverse crossings of the boundary of
$\Omega$ must have opposite signs, a contradiction.
For an ambient Voronoi edge, choose any three noncollinear sites of
its dual polygon; its line is the same equidistant line, so the final
assertion follows.
\end{proof}

For the rest of this section, suppose also that no ambient Voronoi
vertex lies on $\Sigma$.

We next study the intersection with a Voronoi $2$-face. Transversality
first makes it a union of curves. The disk structure of the incident
cells rules out closed loops, leaving intervals whose endpoints lie
on the boundary of the face.

\begin{lemma}[The form of a restricted edge]\label{lem:interval-components}
Let $F$ be an ambient Voronoi $2$-face. Then $F\cap\Sigma$ is a
finite disjoint union of closed intervals. Their interiors lie in
$\relint F$, and their endpoints are exactly $\bd F\cap\Sigma$.
\end{lemma}
\begin{proof}
By \cref{thm:cells-intro}, the plane of $F$ is transverse to $\Sigma$
at every point of $F\cap\Sigma$. In $\relint F$, the intersection
is therefore locally a regular curve. At a point $u\in\Sigma\cap\bd F$,
there is no ambient Voronoi vertex by hypothesis, so the point lies
in the relative interior of an ambient edge $E$. By \cref{lem:vertices},
the direction of $E$ is not tangent to $\Sigma$ at $u$.
The intersection curve lies on $\Sigma$, so its tangent direction
is tangent to $\Sigma$ and therefore cannot be parallel to $E$.
Within the plane of $F$, the curve thus crosses $E$ at a nonzero
angle. Near $u$, the face $F$ occupies one side of the line containing
$E$, so restricting the curve to $F$ retains one branch and its
endpoint $u$, giving a half-interval. Hence $F\cap\Sigma$
is a compact one-dimensional manifold with boundary. It has finitely
many components, each a circle or a closed interval, with the stated
interior and endpoint descriptions.

It remains to rule out a circle component $J$.
Write $F=\Vor v_1\cap\Vor v_2$ for its two incident cells.
Their restrictions $C_{v_1},C_{v_2}$ are disks with disjoint interiors,
and $J\subset\bd C_{v_1}\cap\bd C_{v_2}$.
An embedded circle contained in a topological circle equals the whole
circle, by invariance of domain in dimension one and compactness.
Thus $J=\bd C_{v_1}=\bd C_{v_2}$. Gluing the two disks along this boundary
shows that $C_{v_1}\cup C_{v_2}$ is an embedded $2$-sphere in the connected
surface component containing them. Invariance of domain and
compactness imply that it is the entire component
\cite[Corollary 2B.4]{hatcher2002}.
No site other than $v_1,v_2$ lies in this union, since a site belongs
to the interior of its own ambient Voronoi cell. The component would
therefore have only two sites, contradicting \cref{cor:three-sites}.
\end{proof}

To prove connectivity, it now suffices to count endpoints: each interval
has two, so at most two endpoints allow at most one interval. We use
Shewchuk's two-chain argument. The boundary of a convex Voronoi face
splits into two monotone chains, and the orientation rule allows each
chain to cross the surface at most once.

\begin{lemma}[Restricted-edge connectivity]\label{lem:edges}
For every ambient Voronoi $2$-face $F$, the intersection $F\cap\Sigma$
is either empty or a single closed interval.
\end{lemma}
\begin{proof}
Suppose the intersection is nonempty and write
$F=\Vor v_1\cap\Vor v_2$.
By \cref{lem:interval-components}, it has interval components and
at least two endpoints on $\bd F$.
Intersect $F$ with a sufficiently large square in its plane, chosen
so that the entire compact set $\Sigma$ lies strictly inside the
corresponding bounding cylinder. The resulting $F'$ is a bounded
convex polygon; its new boundary edges and vertices do not intersect
$\Sigma$. Thus $F'\cap\Sigma=F\cap\Sigma$, and all crossings of its
boundary occur on original Voronoi edges. This also handles unbounded
faces $F$.

At an endpoint $u$ on an original boundary edge $E$, choose a third
site $v_3$ incident to $E$ and not collinear with $v_1,v_2$.
Such a site exists because the dual of $E$ is a two-dimensional
polygon containing $v_1$ and $v_2$. A direction vector $N_E$ for $E$ is
normal to $\triangle v_1v_2v_3$. Orient it by $N_E\cdot n_{v_1}>0$.
Apply \cref{thm:orientation} to $v_1,v_2,v_3$ in their positive
cyclic order on the section centered at $u$. It follows that
\begin{equation}\label{eq:upward}
 N_E\cdot n_u>0.
\end{equation}
Let $g$ be the component of $n_{v_1}$ parallel to the plane of $F$.
For every edge direction $N_E$ in that plane, $N_E\cdot g=N_E\cdot n_{v_1}$,
because $n_{v_1}-g$ is perpendicular to the plane.
At the endpoint above, this dot product is positive, so $g\ne0$.
Now suppose an original boundary edge perpendicular to $g$ intersected $\Sigma$.
Its direction would satisfy $N_E\cdot n_{v_1}=N_E\cdot g=0$. But the normal
to a triangle of incident sites containing $v_1$ is parallel to $N_E$,
and \cref{thm:orientation} gives an orientation of this normal with
positive dot product with $n_{v_1}$. This contradiction rules out such
an intersection.

Partition the boundary of the convex polygon $F'$ into its two
chains that are monotone in height $g\cdot x$, directing both chains
from their minimum height to their maximum height. Horizontal edges
at either extreme can be assigned arbitrarily; they contain no
crossing. Every crossing on either chain occurs in the relative
interior of a nonhorizontal original edge, whose upward direction
is precisely the direction in \eqref{eq:upward}.
Consequently every crossing of $\Sigma$ along either directed chain
is from $\Omega$ to its complement. Successive transverse crossings
along a path cannot all have this sign, so each chain contains at
most one crossing. There are therefore at most two endpoints in
all. By \cref{lem:interval-components}, the nonempty intersection
has exactly one interval component.
\end{proof}

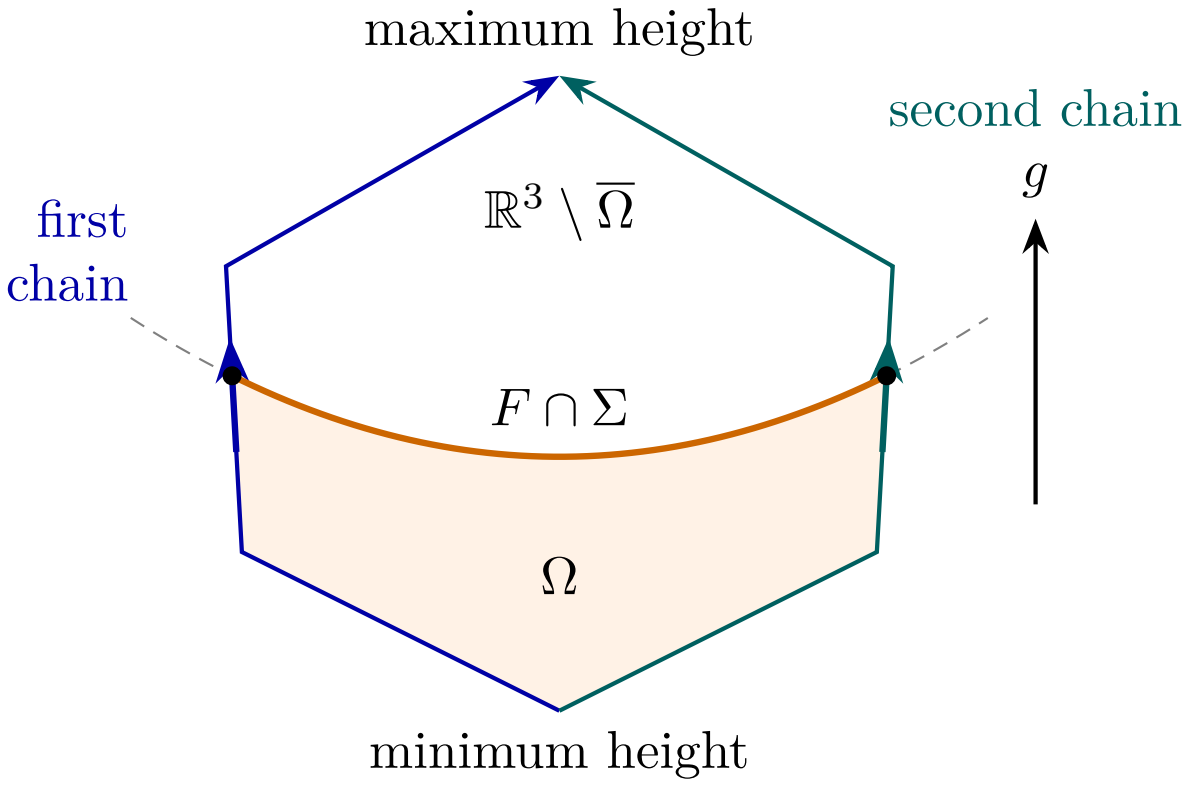
\begin{figure}[t]
\centering
\input{figures/two-chains.tex}
\caption{The two-chain argument in a Voronoi $2$-face. Both boundary
chains run upward in the direction $g$, the projection of $n_{v_1}$.
At every crossing they leave the shaded region $\Omega$, so each
chain crosses at most once. The two crossings are the endpoints of
the restricted edge $F\cap\Sigma$. For an unbounded face, we first
truncate beyond the entire surface.}
\label{fig:chains}
\end{figure}

\begin{proof}[Proof of \cref{thm:main}]
Take $e=317/500$. A sample with $\eps\leq e$ is also an
$e$-sample. For a Voronoi edge that intersects $\Sigma$,
choose a direction along the edge that has positive dot product with
the normal at a fixed incident site. Then \cref{thm:orientation}, using
the algebraic inequality proved in \cref{sec:constants}, guarantees
that every surface crossing in that direction is outward.
For every ambient Voronoi face $F$, its intersection
with $\Sigma$ has the required closed-ball form: a disk if
$\dim F=3$ by \cref{thm:cells-intro}; an interval or the empty set
if $\dim F=2$ by \cref{lem:edges}; a point or the empty set if
$\dim F=1$ by \cref{lem:vertices}; and the empty set if
$\dim F=0$ by hypothesis.

For cells, the boundary identity in \cref{thm:cells-intro} gives
the interior and boundary inclusions of \cref{prop:ball}.
For $2$-faces these follow from \cref{lem:interval-components}.
An intersection on a Voronoi edge lies in its relative interior
because no ambient vertex lies on the surface, and the boundary
of a $0$-ball is empty. All hypotheses of \cref{prop:ball} hold.
Thus $|\RD|$ is homeomorphic to $\Sigma$. Triangulating a polygonal
face preserves the underlying space, proving the last assertion.
\end{proof}

\section{An algebraic proof of the orientation bound}\label{sec:constants}
\Cref{lem:rational} reduces the remaining vertex orientation argument
to proving $F_a>0$. This function bounds $I_{n_p}$ from below, so its
positivity ensures that the projected chords rotate in the positive
direction. We now establish the inequality for the parameters
corresponding to $e=0.634$, completing the algebraic step used in
\cref{thm:orientation} to obtain the sampling guarantee of
\cref{thm:main}.

To simplify the calculation, we express the tangent-ball radii $R,S$
in terms of the normal heights $h=p\cdot n_p$ and $k=-q\cdot n_q$.
The third variable, $\chi=2S(q-p)\cdot n_q/\norm{q-p}^2$, comes from
the chord estimate in \cref{lem:rational}. For $\chi<1$, we replace it
by $\lambda=\chi/[S(1-\chi)]$.

After multiplying $F_a$ by a positive factor, we bound the resulting
expression below by $\mathcal L(h,k,\lambda)$, which is quadratic in the
heights $h,k$. Thus proving $\mathcal L>0$ proves the desired inequality.
For $0\leq \lambda\leq1/2$, completing squares gives positive lower bounds.
For $\lambda\geq1/2$, we first show that the minimum in $h$ occurs at its
largest allowed value, then complete a square in $k$. The endpoint
$\chi=1$ is checked separately.

\begin{lemma}[Positivity of the orientation bound]\label{lem:positivity}
For $a=149511/250000$, the function $F_a$ defined in \eqref{eq:F}
is strictly positive on $[a,1]^2\times[0,1]$.
\end{lemma}

Throughout this section, fix $a=149511/250000$ and $b=1-a$. Put
\[
 H=\frac b2,\qquad \tau=\frac{75}{97},\qquad
 \rho=\frac{1+a}{a},\qquad \sigma=\frac{2b}{a}.
\]
After the two reductions below, we complete the proof of
\cref{lem:positivity} in \cref{sec:height-squares}.

\subsection{A quadratic lower bound for the normal scalar product}
For $R,S\in[a,1]$, define
\[
 h=\frac{a/R-R}{2},\qquad k=\frac{a/S-S}{2},\qquad
 s_h=\sqrt{a+h^2},\qquad s_k=\sqrt{a+k^2}.
\]
Thus $R=s_h-h$, $S=s_k-k$, and $|h|,|k|\leq H$. In the geometric
setting of \cref{lem:rational}, these heights are $p\cdot n_p=h$
and $q\cdot n_q=-k$.

\begin{lemma}[Quadratic normal comparison]\label{lem:height-normal}
For these heights,
\[
 C_a(R,S)\geq \overline C(h,k)
 :=\frac7{75}+\frac94(h^2+k^2).
\]
\end{lemma}
\begin{proof}
The function
\[
 f(s)=1+\sqrt{a+s}-\frac{1+a}{2\sqrt{a+s}}
\]
is concave on $[0,H^2]$, and $d_a(R)=f(h^2)$. Its endpoint values satisfy
\[
 f(0)>\frac{37}{50},\qquad
 f(H^2)=\frac{1+a}{2}>\frac{37}{50}+\frac{73}{50}H^2.
\]
The first inequality follows from the normal-variation margin after
\eqref{eq:normal-bound}; the difference in the second is
$618144167/12500000000000>0$. Concavity therefore gives
$d_a(R)\geq(37+73h^2)/50$, and the same bound holds for $d_a(S)$.
With $s=h^2+k^2$, it follows that
\[
 C_a(R,S)-\overline C(h,k)
 \geq\frac{15987s^2-1338s+28}{15000}>0,
\]
because the quadratic has positive leading coefficient and
discriminant $-300$.
\end{proof}

\subsection{Reducing the orientation bound to a quadratic in the heights}
For $\chi<1$, set $\lambda=\chi/(S(1-\chi))\geq0$ and
$\Delta=1+2s_k\lambda+\lambda^2$. Substitution in \eqref{eq:F} gives
\begin{equation}\label{eq:height-transform}
 \frac{\Delta F_a(R,S,\chi)}{1-\chi}
 =\bigl[C_a(R,S)+\lambda(S-h)\bigr]\Delta-\mathcal E\lambda(1+S\lambda),
 \qquad \mathcal E=\frac{2(b-k^2)}R.
\end{equation}
We may restrict attention to $h,k\geq0$. For fixed $\lambda,|h|,|k|$, the
quantities $C_a,s_h,s_k$ are unchanged by either sign choice. The right-hand
side decreases when $h$ changes to $|h|$, since $1/R=(s_h+h)/a$.
For fixed $|k|$, its coefficient of $S=s_k-k$ is
$\lambda(\Delta-\mathcal E\lambda)\geq0$: indeed, $2s_k\geq2\tau>2b/a\geq \mathcal E$.
Thus changing $k$ to $|k|$ also decreases it. Both changes preserve the
range $R,S\in[a,1]$. The corresponding value
$\chi=S\lambda/(1+S\lambda)$ remains in $[0,1)$.

We will bound \eqref{eq:height-transform} below by
\begin{equation}\label{eq:height-quadratic}
 \mathcal L(h,k,\lambda)=A_{20}(\lambda)h^2+A_{02}(\lambda)k^2+A_{11}(\lambda)hk-A_{10}(\lambda)h-A_{01}(\lambda)k+A_{00}(\lambda),
\end{equation}
The functions $A_{ij}$ depend only on $\lambda$; their subscripts
record the powers of $h$ and $k$ in the corresponding terms. With
$\Delta_0=1+2\tau \lambda+\lambda^2$, they are
\begin{align}
 A_{20}&=\tfrac94\Delta_0,&
 A_{02}&=A_{20}+\rho \lambda+\bigl[2+\rho(\tau-H)\bigr]\lambda^2,\nonumber\\
 A_{11}&=\sigma \lambda^2,&
 A_{10}&=\lambda\bigl[\Delta_0+\sigma(1+\tau \lambda)\bigr],\label{eq:height-coefficients}\\
 A_{01}&=\lambda(\Delta_0-\rho b\lambda),&
 A_{00}&=\tfrac7{75}\Delta_0+\tau \lambda(1+\lambda^2)+2a\lambda^2-\rho b\lambda(1+\tau \lambda).\nonumber
\end{align}
In particular, $A_{20},A_{02},A_{11}$ are nonnegative, and $A_{20},A_{02}$ are positive.

\begin{lemma}[Quadratic reduction]\label{lem:height-reduction}
For $0\leq h,k\leq H$ and $\lambda\geq0$, the right-hand side of
\eqref{eq:height-transform} is at least $\mathcal L(h,k,\lambda)$.
\end{lemma}
\begin{proof}
Use \cref{lem:height-normal} and
$s_h\leq(1+a)/2$ to replace $C_a$ by $\overline C$ and $\mathcal E$ by
\[
 \mathcal E_+=\frac{2(b-k^2)}a\left(\frac{1+a}{2}+h\right).
\]
These replacements give a lower bound. Using $s_k^2=a+k^2$, its
difference from $\mathcal L$ is exactly
\begin{align*}
 &(s_k-\tau)\lambda
   \bigl[1+2\overline C+\lambda^2-\{2(h+k)+\mathcal E_+\}\lambda\bigr]\\
 &\qquad+\frac{2hk^2}{a}\lambda\bigl[1+(\tau-k)\lambda\bigr]
   +\rho k^2(H-k)\lambda^2.
\end{align*}
All three terms are nonnegative. For the first, $s_k\geq\sqrt a>\tau$,
$2(h+k)+\mathcal E_+\leq2b+2b/a<43/20$, and hence its bracket is at least
\[
 \lambda^2-\frac{43}{20}\lambda+\frac{89}{75}>0.
\]
This quadratic has discriminant $-149/1200$. The other terms are
nonnegative because $0\leq k\leq H<\tau$.
\end{proof}

\subsection{Proving positivity by completing squares}\label{sec:height-squares}
\begin{proof}[Proof of \cref{lem:positivity}]
It remains to show $\mathcal L>0$ on
$[0,H]^2\times[0,\infty)$. Its degree in $\lambda$ is three.

First suppose $0\leq \lambda\leq1/2$ and write
$\mathcal L=\kappa_0+\kappa_1\lambda+\kappa_2\lambda^2+\kappa_3\lambda^3$. With $t=2\lambda$, the cubic identity
\[
 \mathcal L=\beta_0(1-t)^3+3\beta_1t(1-t)^2
           +3\beta_2t^2(1-t)+\beta_3t^3
\]
expresses it as a convex combination, where
\[
 \beta_0=\kappa_0,\quad \beta_1=\kappa_0+\kappa_1/6,\quad
 \beta_2=\kappa_0+\kappa_1/3+\kappa_2/12,\quad \beta_3=\mathcal L(h,k,1/2).
\]
Here $\beta_0=7/75+9(h^2+k^2)/4>0$. Substitution from
\eqref{eq:height-coefficients} and comparison of coefficients, using
$h,k\geq0$, gives
\begin{align*}
 \beta_1&\geq\frac{14}{5}h^2+\frac{13}{4}k^2
             -\frac25h-\frac16k+\frac1{15},\\
 \beta_2&\geq\frac72h^2+\frac{19}{4}k^2
             -h-\frac38k+\frac{79}{1000},\\
 \beta_3&\geq\frac{91}{20}h^2+\frac{27}{4}k^2+\frac13hk
             -\frac{35}{18}h-\frac34k+\frac{113}{500}.
\end{align*}
Completing squares, these three quadratics have respective minima
\[
 \frac{823}{16380},\qquad
 \frac{181}{1064000},\qquad
 \frac{52161}{44186000},
\]
all positive. This proves the first range.

Now suppose $\lambda\geq1/2$. Since $h,k\leq H$,
\[
 \frac{\partial\mathcal L}{\partial h}
 =2A_{20}h+A_{11}k-A_{10}\leq2A_{20}H+A_{11}H-A_{10}<0.
\]
For the last inequality, writing $\lambda=1/2+s$ in
$A_{10}-2A_{20}H-A_{11}H$ gives a cubic whose coefficients exceed
$1/25,3,29/10$ in degrees zero, one, and two, and whose leading
coefficient is one. Thus the minimum in $h$ occurs at $h=H$.

Put $S_0=A_{00}+A_{20}H^2-A_{10}H$ and $T_0=A_{01}-A_{11}H$, so that
$\mathcal L(H,k,\lambda)=S_0+A_{02}k^2-T_0k$. To keep the constraint $k\leq H$
in the square completion, set
\[
 \eta=\lambda(\lambda-5/9)^2\geq0.
\]
The identity
\begin{equation}\label{eq:height-square}
 \mathcal L(H,k,\lambda)
 =(A_{02}+\eta)\left(k-\frac{T_0+\eta H}{2(A_{02}+\eta)}\right)^2
 +\frac{\mathcal P(\lambda)}{4(A_{02}+\eta)}+\eta k(H-k),
\end{equation}
where
\[
 \mathcal P(\lambda)=4(A_{02}+\eta)S_0-(T_0+\eta H)^2,
\]
reduces the remaining claim to $\mathcal P(\lambda)>0$.

This last polynomial has degree six. Expanding at $\lambda=5/9$ as
$\mathcal P(5/9+s)=\sum_{i=0}^6\gamma_is^i$ gives the rational bounds
\begin{gather*}
 \gamma_0>\frac{27}{10000},\qquad -\frac{69}{1000}<\gamma_1<0,
 \qquad \gamma_2>25,\qquad 0<\gamma_3<59,\\
 \gamma_4>44,\qquad 0<\gamma_5<14,\qquad \gamma_6>0.
\end{gather*}
For $s\geq-1/18$, use $s^3\geq-s^2/18$ and
$s^5\geq-s^4/18$ to obtain
\[
 \mathcal P(5/9+s)>
 \frac{27}{10000}-\frac{69}{1000}|s|+21s^2>0.
\]
The final quadratic in $|s|$ has negative discriminant.
Equation~\eqref{eq:height-square} proves $\mathcal L>0$ in the second
range as well.

For $\chi<1$, \cref{lem:height-reduction} and
\eqref{eq:height-transform} now give $F_a(R,S,\chi)>0$. At $\chi=1$,
$F_a=1-h/S\geq1-H/a>0$, completing the proof.
\end{proof}

\section*{AI Statement}
This paper was produced in collaboration with GPT~6 Astra. The author
was familiar with the limiting steps in existing proofs of sampling
bounds for restricted Delaunay triangulations and used this understanding
to direct Astra's search for improvements. Astra suggested the use of
sphere sections and generated all the proofs. The author checked all the
proofs. The author and Astra revised the exposition for clarity.

\begingroup
\small
\bibliographystyle{plainurl}
\bibliography{references}
\endgroup
\end{document}

%% file: figures/auxiliary-balls.tex
\begin{tikzpicture}[>=Stealth,font=\small]
  \pgfmathsetmacro{\sectionradius}{317/500}
  \pgfmathsetmacro{\surfaceheight}{\sectionradius^2/(2*1.3)}
  \pgfmathsetmacro{\sectionx}{sqrt(\sectionradius^2-\surfaceheight^2)}
  \pgfmathsetmacro{\normalx}{\sectionx/1.3}
  \pgfmathsetmacro{\normaly}{\surfaceheight/1.3-1}
  \pgfmathsetmacro{\radiusplus}{sqrt(1-\sectionradius^2+\surfaceheight^2)-\surfaceheight}
  \pgfmathsetmacro{\radiusminus}{sqrt(1-\sectionradius^2+\surfaceheight^2)+\surfaceheight}
  \foreach \panel/\offset in {0/0,1/7.0} {
    \begin{scope}[xshift=\offset cm,scale=2.1]
      \coordinate (O) at (0,0);
      \coordinate (Y) at (\sectionx,\surfaceheight);
      \coordinate (Zp) at
        ({\sectionx+\radiusplus*\normalx},{\surfaceheight+\radiusplus*\normaly});
      \coordinate (Zm) at
        ({\sectionx-\radiusminus*\normalx},{\surfaceheight-\radiusminus*\normaly});
      \ifnum\panel=0
        \fill[black!2] (O) circle[radius=1];
        \draw[black!55] (O) circle[radius=1];
        \draw[blue!65!black,densely dashed] (O) circle[radius=\sectionradius];
        \draw[black!45] (O)--(-1,0) node[midway,below] {$1$};
        \draw[blue!65!black] (O)--(Y)
          node[midway,above,fill=white,inner sep=1pt] {$e$};
        \node at (0.05,1.55) {$\|q\|=e,\qquad\|z_\pm\|=1$};
      \else
        \filldraw[fill=blue!5,draw=blue!65!black] (Zm) circle[radius=\radiusminus];
        \filldraw[fill=orange!8,draw=orange!85!black] (Zp) circle[radius=\radiusplus];
        \draw[black!35,densely dashed] (O) circle[radius=1];
      \fi
      \draw[black,thick] plot[domain=-137:-30,samples=70]
        ({1.3*cos(\x)},{1.3+1.3*sin(\x)});
      \node at (-0.91,0.53) {$\Sigma$};
      \draw[blue!65!black] (Y)--(Zm)
        node[midway,left,fill=white,inner sep=1pt] {$R_-$};
      \draw[orange!85!black] (Y)--(Zp)
        node[midway,left,fill=white,inner sep=1pt] {$R_+$};
      \draw[orange!85!black,->] (Zp)--
        ($(Zp)+({0.20*\normalx},{0.20*\normaly})$)
        node[below right,inner sep=1pt] {$n_q$};
      \fill (O) circle[radius=0.65pt] node[below,yshift=-2pt] {$u=0$};
      \fill (Y) circle[radius=0.65pt];
      \node at ($(Y)+(0.14,-0.05)$) {$q$};
      \fill[blue!65!black] (Zm) circle[radius=0.65pt]
        node[above left] {$z_-$};
      \fill[orange!85!black] (Zp) circle[radius=0.65pt]
        node[right] {$z_+$};
      \ifnum\panel=0
        \node at (0.08,-1.35) {(a) Normal-line intersections};
      \else
        \node at (0.30,-1.35) {(b) Empty tangent balls};
      \fi
    \end{scope}
  }
\end{tikzpicture}

%% file: figures/chord-rotation.tex
\begin{tikzpicture}[scale=0.9,>=Stealth,font=\small]
  \fill[blue!4] (0,-2.05) rectangle (4.8,2.05);
  \draw[gray,densely dashed] (0,-2.1)--(0,2.1);
  \coordinate (p) at (0,0);
  \coordinate (q) at (3.1,-1.35);
  \coordinate (r) at (3.25,1.22);
  \fill[blue!12] (p)--(q)--(r)--cycle;
  \draw[black,thick] (0,0)
    .. controls (0,-1.6) and (1.9,-2.1) .. (q)
    .. controls (4.5,-0.8) and (4.3,0.6) .. (r)
    .. controls (1.9,2.0) and (0,1.55) .. (0,0);
  \draw[blue!65!black,thick,->] (p)--(q);
  \draw[blue!65!black,thick,->] (p)--(r);
  \draw[blue!65!black] (q)--(r);
  \draw[orange!85!black,->,thick] (-23.5:1.0)
    arc[start angle=-23.5,end angle=20.6,radius=1.0];
  \node[orange!85!black] at (2.18,0.1) {$0<\Delta\theta<\pi$};
  \fill (p) circle (1.6pt) node[left] {$0$};
  \fill (q) circle (1.6pt) node[below right] {$P_m(q_1-p)$};
  \fill (r) circle (1.6pt) node[above right] {$P_m(q_2-p)$};
  \node[black!70,align=left] at (6.1,0.0)
    {$m=n_p$\\[3pt]$m^\perp$ oriented by $m$};
\end{tikzpicture}

%% file: figures/two-chains.tex
\begin{tikzpicture}[scale=1.05,>=Stealth,font=\small]
  \begin{scope}
    \clip (0,-2)--(-2,-1)--(-2.1,0.8)--(0,2)--(2.1,0.8)--(2,-1)--cycle;
    \fill[orange!10] (-2.6,-2.4)--(2.6,-2.4)--(2.6,0.4112)
      -- plot[domain=2.6:-2.6,samples=60] (\x,{0.12*\x*\x-0.4})--cycle;
  \end{scope}
  \draw[gray,densely dashed] plot[domain=-2.7:2.7,samples=70] (\x,{0.12*\x*\x-0.4});
  \draw[blue!65!black,thick,->] (0,-2)--(-2,-1)--(-2.1,0.8)--(0,2);
  \draw[teal!75!black,thick,->] (0,-2)--(2,-1)--(2.1,0.8)--(0,2);
  \draw[blue!65!black,very thick,->] (-2.035,-0.37)--(-2.075,0.35);
  \draw[teal!75!black,very thick,->] (2.035,-0.37)--(2.075,0.35);
  \draw[orange!80!black,very thick]
    plot[domain=-2.0617:2.0617,samples=60] (\x,{0.12*\x*\x-0.4});
  \fill (-2.0617,0.1101) circle (1.7pt);
  \fill (2.0617,0.1101) circle (1.7pt);
  \node[above] at (0,-0.33) {$F\cap\Sigma$};
  \node at (0,-1.15) {$\Omega$};
  \node at (0,1.15) {$\R^3\setminus\overline\Omega$};
  \draw[->,thick] (3,-0.7)--(3,1.1) node[above] {$g$};
  \node[blue!65!black,align=right] at (-3.1,0.9) {first\\chain};
  \node[teal!75!black,align=left] at (3,1.8) {second chain};
  \node[below] at (0,-2) {minimum height};
  \node[above] at (0,2) {maximum height};
\end{tikzpicture}